\documentclass[12pt,journal,onecolumn]{IEEEtran}
\usepackage[letterpaper,margin=1in]{geometry}
\ifdefined\XeTeXversion
  \usepackage{fontspec}
\fi
\usepackage{amsmath,amssymb,graphicx,booktabs,cite,algorithmic}
\newtheorem{theorem}{Theorem}
\newtheorem{lemma}{Lemma}
\newtheorem{corollary}{Corollary}
\newtheorem{proposition}{Proposition}
\newtheorem{definition}{Definition}
\newtheorem{example}{Example}
\newcounter{algorithm}

\newenvironment{procedure}[3][t]{%
  \begin{figure}[#1]\refstepcounter{algorithm}\label{#3}%
  \footnotesize\hrule\smallskip
  \noindent\textbf{Algorithm \thealgorithm}\enspace #2\par\smallskip
  \hrule\smallskip
}{\smallskip\hrule\end{figure}}
\begin{document}

\title{A Direct Construction of Binary Ring FCSRs\\with Given Connection Integers}
\author{Zhiqiang Lin, Chunming Tang and Zhihong Deng%
\thanks{Zhiqiang Lin and Chunming Tang are with PEI DINGYI Institute of Cryptology and School of Mathematics and Information Science, Guangzhou University, Guangzhou, 510006 China.}
\thanks{Zhihong Deng is with the School of Computer, University of South China, Hengyang 421001, China.}
\thanks{Correspondence: Chunming Tang (ctang@gzhu.edu.cn)}}
\maketitle

\begin{abstract}
A feedback with carry shift register is a sequence generator whose
feedback function uses integer addition with carry. Such registers
have been used in the design of stream ciphers and lightweight hash
functions. The ring representation introduced by Arnault and
coauthors allows feedback connections to be distributed among the
register cells. In 2011, they conjectured that every given connection
integer admits a transition matrix with a critical path of length
one and a fan-out of two. We resolve this conjecture. Given an odd
integer \(q\geq 3\) of bit length \(L\), our algorithm directly
constructs a binary ring feedback with carry shift register with
connection integer \(-q\). Its transition matrix \(A\) has order
\(n=\lfloor\log_2(3q/2)\rfloor\leq L\) and satisfies
\(\det(I_n-2A)=-q\). The maximum row and column weights of \(A\) are
both two. The construction uses cofactors to realize the signed
digits of the non-adjacent form of \(q\) without introducing cross
products in the determinant. It determines the register length and
all feedback positions in \(O(L)\) time and \(O(L)\) space.
\end{abstract}


\section{Introduction}\label{sec:intro}

\IEEEPARstart{K}{lapper} and Goresky~\cite{adic,klapper} introduced
feedback with carry shift registers (FCSRs) as an alternative to
linear feedback shift registers (LFSRs). In a binary LFSR the feedback
bits are added modulo two. In a binary FCSR they are added as integers
and the carry is retained for the next clock cycle. The output
sequences of FCSRs can be studied in the ring of \(2\)-adic integers.
The connection integer of an FCSR plays a role analogous to that of
the connection polynomial of an LFSR.

The choice of a register representation affects the hardware required
to generate a sequence. Arnault \emph{et al.}~\cite{revisiting} proposed
randomized algorithms that generate LFSRs with optimal values for two
hardware parameters and test their connection polynomials for
primitivity. Rajski \emph{et al.}~\cite{rajski} reduced the number of
XOR gates in certain LFSR implementations of a given characteristic
polynomial.
For nonlinear feedback shift registers (NFSRs), Pan \emph{et al.}~\cite{pan}
constructed Galois NFSRs that generate the same sets of sequences as
given Fibonacci NFSRs.

The two classical representations of FCSRs are the Fibonacci and
Galois representations~\cite{goresky}. In the former, several
feedback bits are added to update one cell. In the latter, one
feedback bit is used to update several cells. Arnault
\emph{et al.}~\cite{sac} introduced the ring representation, in
which both the sources and the destinations of the feedback bits can
be distributed among the cells. The matrix approach of Arnault
\emph{et al.}~\cite{matrix} relates the connection integer and the
hardware characteristics of an FCSR to its transition matrix.

In the F-FCSR family of stream ciphers, a linear filter combines
selected bits of the main register~\cite{ffcsr}. The software-oriented
stream cipher X-FCSR uses two 256-bit FCSRs~\cite{xfcsr}.
Gundaram \emph{et al.}~\cite{gundaram} used a binary ring FCSR and a
linear filter in the stream cipher RFF8. Other applications include
the GLUON family of lightweight hash functions~\cite{gluon},
satellite image encryption using three Galois FCSRs~\cite{tbahriti},
and pseudorandom number generation using quartic vectorial
FCSRs~\cite{bouhnik}.

\subsection{Binary Ring FCSRs}

At time \(t\), the main and carry registers of a binary ring
FCSR are the column vectors
\[
\begin{aligned}
 m(t)&=(m_1(t),\ldots,m_n(t))^\top\in\{0,1\}^n,\\
 c(t)&=(c_1(t),\ldots,c_n(t))^\top\in\mathbb Z^n.
\end{aligned}
\]
The binary transition matrix \(A=(a_{ij})_{1\le i,j\le n}\)
determines the update~\cite{sac,matrix}
\[
 A\,m(t)+c(t)=m(t+1)+2c(t+1).
\]
Division of each entry on the left by \(2\) gives the new main bit
as the remainder and the new carry as the quotient. The ring shift
requires
\[
 a_{i,i+1}=1\quad(1\le i<n),\qquad a_{n1}=1.
\]
We call the positions of all other ones in \(A\) the
\emph{feedback positions}.

Multiplying the update equation by \(2^{t+1}\) and summing over
\(t\geq0\) in the \(2\)-adic integers gives
\[
 (I_n-2A)\sum_{t\geq0}m(t)2^t=m(0)+2c(0).
\]
Since \(I_n-2A\) is the identity modulo \(2\), its determinant is
odd. Multiplication by the adjugate shows that the series observed
in each main cell can be written as a rational number with common
denominator \(\det(I_n-2A)\). This determinant is called the
\emph{connection integer}~\cite{matrix}.

Let the connection integer be \(-q\), where \(q\geq3\). If the
initial state gives
\[
 \sum_{t\geq0}m_i(t)2^t=-\frac{u}{q},\qquad
 0<u<q,\quad \gcd(u,q)=1,
\]
then the sequence in cell \(i\) is purely periodic and its least
period is the multiplicative order of \(2\) modulo
\(q\)~\cite{matrix},
\[
 \operatorname{ord}_q(2)=\min\{s\in\mathbb Z_{>0}:2^s\equiv1\pmod q\}.
\]
For an odd prime power \(q\), this sequence is an \(\ell\)-sequence
if and only if \(2\) is a primitive root modulo \(q\)~\cite{matrix,largeperiod}.
Its period is then \(\varphi(q)\), where \(\varphi\) is Euler's
totient function. In particular, the period is \(q-1\) for prime \(q\).

Decimations of \(\ell\)-sequences yield families with ideal
arithmetic crosscorrelation~\cite{arithmetic}. Edemskiy~\cite{edemskiy}
gave necessary and sufficient conditions on the connection integer
for the existence of families of binary FCSR sequences with ideal
arithmetic autocorrelation. These properties motivate the choice
of the connection integer before the transition matrix.

\subsection{Hardware Criteria and the Construction Problem}

The main register of a ring FCSR can be implemented by a cascade
of flip-flops. The feedbacks are implemented by adders with carry.
We consider two hardware criteria~\cite{matrix,fast}.

\emph{Critical path length.}
This is the maximum number of adders traversed by a signal in one
clock cycle. A shorter critical path permits a higher clock frequency.
The weight of row \(i\) of \(A\) is the number of main bits added
to update cell \(i\). Since each stage of parallel adders combines
its inputs in pairs, the critical path length is
\[
 \left\lceil\log_2\left(\max_{1\leq i\leq n}
 \sum_{j=1}^n a_{ij}\right)\right\rceil .
\]

\emph{Fan-out.}
This is the maximum number of cell updates that use the output of
one flip-flop. A smaller fan-out reduces the load on each output.
Since column \(j\) specifies the cells that use the output of
cell \(j\), the fan-out is
\[
 \max_{1\leq j\leq n}\sum_{i=1}^n a_{ij}.
\]

For the ring shift alone, every row and column has weight one.
A feedback at \((i,j)\) raises the weights of row \(i\) and column
\(j\) to at least two. If the feedbacks occupy distinct rows and
distinct columns, each affected cell requires only one adder and
each main bit is used at most twice. Hence a critical path of
length one and a fan-out of two are simultaneously optimal among
ring FCSRs with at least one feedback.

Arnault \emph{et al.}~\cite{matrix} conjectured that every
given connection integer admits a transition matrix with a
critical path of length one and a fan-out of two.

\noindent\textbf{Problem (binary ring FCSRs).}
Given an odd integer \(q\geq3\), let \(L=\lfloor\log_2 q\rfloor+1\).
Construct a binary matrix \(A\) containing the ring shift, with
maximum row weight two and maximum column weight two, such that
\begin{equation}\label{eq:problem}
 B=(b_{ij})=I_n-2A,\quad \det B=-q,\quad 2\leq n\leq L.
\end{equation}

\begin{example}\label{ex:29}
For \(q=29\), the feedback positions \((2,1)\) and \((3,3)\)
give the following matrices of order five.
\[
 \setlength{\arraycolsep}{2.5pt}
 A=\begin{pmatrix}
 0&1&0&0&0\\
 1&0&1&0&0\\
 0&0&1&1&0\\
 0&0&0&0&1\\
 1&0&0&0&0
 \end{pmatrix},\qquad
 B=\begin{pmatrix}
 1&-2&0&0&0\\
 -2&1&-2&0&0\\
 0&0&-1&-2&0\\
 0&0&0&1&-2\\
 -2&0&0&0&1
 \end{pmatrix}.
\]
Here \(\det B=-29\). We have \(29\equiv1\pmod4\), and the only
one on the diagonal of \(A\) is \(a_{33}=1\), giving \(b_{33}=-1\).
\end{example}

In general, the number of ones on the diagonal of \(A\) must be
odd if \(q\equiv1\pmod4\) and even if \(q\equiv3\pmod4\).
In particular, a zero diagonal in \(A\) requires \(q\equiv3\pmod4\).

\subsection{Previous Results and Our Contribution}

Arnault \emph{et al.}~\cite{matrix} proposed choosing transition
matrices with good hardware properties and then testing their
connection integers. For a given integer, Pei
\emph{et al.}~\cite{pei} obtained a ternary construction using the
non-adjacent form (NAF). Their theorem assumes that \(q\) and
\((q-1)/2\) are prime, that \(2\) is a primitive root modulo \(q\),
and that the NAF has constant digit \(-1\).
Their construction places signed digits directly in the transition
matrix. They left the binary case open.

Lin \emph{et al.}~\cite{diffusion} developed constructions of ring
LFSRs and ring FCSRs with low diffusion delay. Lin \emph{et al.}~\cite{fast}
gave fast algorithms for finding binary ring FCSRs whose connection
integers satisfy prescribed arithmetic conditions.

Two difficulties arise in the binary case. First, a negative NAF
digit cannot be used as an entry of \(A\). Second, even if each
term can be realized separately, the determinant can contain
products of several terms.

We give a direct solution of~\eqref{eq:problem} for every odd
\(q\geq3\). We group consecutive nonzero terms of the NAF whose
exponents differ by two. For each group we choose entries whose
contributions to the determinant add without cross products.
We obtain the required signs from the cofactors and assign the row
and column indices recursively. This gives a binary ring realization
of the two hardware parameters in the conjecture with
\(n=\lfloor\log_2(3q/2)\rfloor\in\{L-1,L\}\). The construction
requires no search over transition matrices.

Section~\ref{sec:det} gives the determinant identities used in the
construction. Sections~\ref{sec:alg} and~\ref{sec:proof} present
the algorithm and prove its correctness. Section~\ref{sec:complexity}
analyzes the complexity, and Section~\ref{sec:example} gives a
complete example.
\section{Properties of the Determinant}\label{sec:det}

We first construct a matrix \(\overline B=(\bar b_{ij})\) of
order \(n\) with determinant \(2^n-q\). Changing its lower left
entry from \(0\) to \(-2\) gives the required matrix \(B\).

\begin{definition}\label{det:def}
Start with the \(n\times n\) upper bidiagonal matrix
\[
 \begin{pmatrix}
  1 & -2 & 0 & \cdots & 0\\
  0 & 1 & -2 & \ddots & \vdots\\
  \vdots & \ddots & \ddots & \ddots & 0\\
  0 & \cdots & 0 & 1 & -2\\
  0 & 0 & \cdots & 0 & 1
 \end{pmatrix}.
\]
We call this matrix \emph{empty} since it has no feedback entries.
Choose feedback positions
\[
 \mathcal{E}\subseteq
 \{(i,j):1\le j\le i\le n\}\setminus\{(n,1)\}
\]
in distinct rows and columns. Subtract \(2\) at each position
in \(\mathcal{E}\) to obtain \(\overline B\). Thus each selected
entry is \(-1\) on the diagonal or \(-2\) below it, and
\(\bar b_{n1}=0\).
\end{definition}

Write \(B_m(\mathcal{E})\), or \(B_m\), for the analogous matrix
of order \(m\), allowing \((m,1)\) when \(m<n\). Thus
\(\overline B=B_n(\mathcal{E})\). Padding \(B_m\) to order \(n\)
keeps the same positions \(\mathcal{E}\) and preserves the determinant,
since the added diagonal block is unit upper triangular.

\subsection{Changing One Entry}

Write \([p,r]=\{j\in\mathbb Z:p\le j\le r\}\).
Let \(B_m[p:r]\) denote the principal submatrix of \(B_m\)
formed by rows \(p,\ldots,r\) and columns \(p,\ldots,r\).
For \(p>r\), no rows or columns are selected and we set
\(\det B_m[p:r]=1\).
Denote the cofactor of entry \((i,j)\) by
\(\operatorname{coj}_{ij}(B_m)\).

\begin{lemma}\label{det:single}
For \(1\leq j\leq i\leq m\),
\begin{equation}\label{det:cofactor}
\begin{aligned}
 \operatorname{coj}_{ij}(B_m)
 &=2^{i-j}\det B_m[1:j-1]\\
 &\quad{}\times\det B_m[i+1:m].
\end{aligned}
\end{equation}
\end{lemma}

\begin{IEEEproof}
Delete row \(i\) and column \(j\). Partition the remaining rows into
\([1,j-1]\), \([j,i-1]\), and \([i+1,m]\), and the remaining columns
into \([1,j-1]\), \([j+1,i]\), and \([i+1,m]\), respectively.
All entries above the first superdiagonal of \(B_m\) are
zero. Hence the resulting matrix is block lower triangular.
The first and last blocks give the two principal minors in
\eqref{det:cofactor}. The first contributes \(1\) when \(j=1\),
and the last contributes \(1\) when \(i=m\). The middle block is
lower triangular with \(i-j\) diagonal entries equal to \(-2\),
so its determinant is \((-2)^{i-j}\), also valid for \(i=j\).
The cofactor sign gives
\((-1)^{i+j}(-2)^{i-j}=2^{i-j}\).
\end{IEEEproof}

By linearity in row \(i\), subtracting \(2\) at \((i,j)\)
changes the determinant by \(-2\operatorname{coj}_{ij}(B_m)\).
For \(m=i=n\) and \(j=1\), both principal minors in
\eqref{det:cofactor} equal \(1\). Thus
\(\operatorname{coj}_{n1}(\overline B)=2^{n-1}\).
Setting \(b_{n1}=-2\) gives
\begin{equation}\label{det:close}
\begin{aligned}
 \det B&=\det\overline B-2^n,\\
 \det B=-q&\iff\det\overline B=2^n-q.
\end{aligned}
\end{equation}

\subsection{Leading Principal Minors}

\begin{corollary}\label{det:leading}
Let \(D_0=1\) and \(D_i=\det B_m[1:i]\) for \(1\le i\le m\).
If row \(i\) contains no position in \(\mathcal{E}\),
then \(D_i=D_{i-1}\). If \((i,j)\in \mathcal{E}\), then
\begin{equation}\label{det:recurrence}
 D_i=D_{i-1}-2^{i-j+1}D_{j-1}.
\end{equation}
\end{corollary}

\begin{IEEEproof}
Before subtracting \(2\) in row \(i\), expansion along the last
row of the leading submatrix of order \(i\) gives \(D_{i-1}\).
By \eqref{det:cofactor}, its cofactor at \((i,j)\) is
\(2^{i-j}D_{j-1}\). This gives \eqref{det:recurrence}, including
\(D_i=-D_{i-1}\) when \(j=i\).
\end{IEEEproof}

In \eqref{det:recurrence}, \(j<i\) gives
\(D_i\equiv D_{i-1}\pmod4\), whereas \(j=i\) reverses the sign.
Since \(n\geq2\), \eqref{det:close} gives
\[
 -q=\det B\equiv(-1)^{\operatorname{tr}A}\pmod4.
\]
This proves the parity condition stated after Example~\ref{ex:29}.

\begin{example}\label{det:ex19}
Let \(q=19\), \(n=4\), and \(\mathcal{E}=\{(2,1)\}\).
Padding \(B_2\) to order four and then setting \(b_{41}=-2\) gives
\[
 \setlength{\arraycolsep}{2.8pt}
 \renewcommand{\arraystretch}{1.13}
 \overline B=
 \left(\begin{array}{cc|cc}
  1&-2&0&0\\
  -2&1&-2&0\\ \hline
  0&0&1&-2\\
  \boxed{0}&0&0&1
 \end{array}\right),
 \quad
 B=
 \left(\begin{array}{cc|cc}
  1&-2&0&0\\
  -2&1&-2&0\\ \hline
  0&0&1&-2\\
  \boxed{-2}&0&0&1
 \end{array}\right).
\]
By \eqref{det:recurrence}, \(D_1=1\), \(D_2=1-2^2=-3\), and
\(D_3=D_4=-3\). Hence \eqref{det:close} gives
\(\det B=-3-2^4=-19\).
\end{example}

\subsection{Changing Several Entries}

Associate the interval \([j,i]\) with position \((i,j)\). If the
intervals of the new positions intersect pairwise, the changes in
the determinant can be computed independently.

\begin{lemma}\label{det:multiple}
Let \(B_m\) and \(B'_m\) correspond to \(\mathcal{E}\) and
\(\mathcal{E}\cup\mathcal{F}\), respectively, where
\(\mathcal{E}\cap\mathcal{F}=\varnothing\).
If the intervals \([j,i]\) for \((i,j)\in\mathcal{F}\) intersect
pairwise, then
\begin{equation}\label{det:sum}
\begin{aligned}
 \det B'_m
 &=\det B_m\\
 &\quad-\sum_{(i,j)\in \mathcal{F}}2^{i-j+1}
       \det B_m[1:j-1]\\
 &\hspace{4.7em}{}\times\det B_m[i+1:m].
\end{aligned}
\end{equation}
\end{lemma}

\begin{IEEEproof}
For distinct \((i,j),(r,s)\in \mathcal{F}\), the intersection of \([j,i]\)
and \([s,r]\) implies \(r\geq j\) and \(s\leq i\). Thus \((r,s)\)
lies in neither principal submatrix in \eqref{det:cofactor} for
\((i,j)\). Subtracting \(2\) at the positions in \(\mathcal{F}\) one at a
time therefore leaves the cofactor at each remaining position
unchanged. Summing the changes proves \eqref{det:sum}.
\end{IEEEproof}

\begin{example}\label{det:ex25}
Let \(m=6\), \(\mathcal{E}=\{(3,3)\}\), and \(\mathcal{F}=\{(5,1),(6,4)\}\).
The intervals \([1,5]\) and \([4,6]\) intersect in \([4,5]\).
The matrix \(B_6\) is upper triangular with determinant
\(-1\). Inserting the two entries gives
\[
 B'_6=
 \begin{pmatrix}
  1&-2&0&0&0&0\\
  0&1&-2&0&0&0\\
  0&0&-1&-2&0&0\\
  0&0&0&1&-2&0\\
  -2&0&0&0&1&-2\\
  0&0&0&-2&0&1
 \end{pmatrix}.
\]
The two factors in \eqref{det:sum} for each position are
\[
\begin{array}{c|cc}
 (i,j)&\det B_6[1:j-1]&\det B_6[i+1:6]\\ \hline
 (5,1)&\det B_6[1:0]=1&\det B_6[6:6]=1\\
 (6,4)&\det B_6[1:3]=-1&\det B_6[7:6]=1 .
\end{array}
\]
Thus \(\det B'_6=-1-2^5-2^3(-1)=-25\).
\end{example}

\subsection{Matrix Extension by Signed Powers of Two}\label{sec:signed}

In \eqref{det:sum}, the interval length \(i-j+1\) determines
the exponent. To realize a signed power of two, we make the
product of the two principal minors equal to \(1\) or \(-1\).

\begin{corollary}\label{det:extension}
Let \(v,\tau\in\{-1,1\}\), \(m'\ge1\), \(0\le m\le m'\), and
\(0\le r\le m'-m\). Start with the empty matrix of
order \(m'\). If \(m>0\), embed \(B_m\) in rows and columns
\([r+1,r+m]\) by shifting each \((i,j)\in\mathcal{E}\)
to \((i+r,j+r)\).
If \(v\ne\tau\), choose \(g\in[1,m']\setminus[r+1,r+m]\) and set
the diagonal entry at \(g\) to \(-1\).

Choose a set \(\mathcal{F}\) of new positions strictly below
the diagonal and set their entries to \(-2\), obtaining \(B'_{m'}\).
Assume all selected positions occupy distinct rows and columns
and the following conditions hold.
\begin{enumerate}
\item[(i)] The intervals \([j,i]\) for \((i,j)\in \mathcal{F}\) intersect
pairwise.
\item[(ii)] If \(m\ge1\), each such interval contains
\([r+1,r+m]\) except possibly one endpoint, whose diagonal
entry must then be \(1\).
\end{enumerate}
For each \((i,j)\in \mathcal{F}\), put
\[
 c_{ij}=
 \begin{cases}
  -\tau,&v\ne\tau\ \text{and}\ g\notin[j,i],\\
  \tau,&\text{otherwise}.
 \end{cases}
\]
Then
\begin{equation}\label{det:signed}
 \tau\det B'_{m'}
 =vD_m-\sum_{(i,j)\in \mathcal{F}}c_{ij}2^{i-j+1}.
\end{equation}
\end{corollary}

\begin{IEEEproof}
Before inserting \(\mathcal{F}\), the matrix is block upper
triangular. The indices outside \([r+1,r+m]\) contribute the
product of their diagonal entries, namely \(v\tau\). The determinant
is therefore \(v\tau D_m\), including \(v\tau D_0=v\tau\)
when \(m=0\).

By (i), Lemma~\ref{det:multiple} applies. For each \((i,j)\in \mathcal{F}\),
condition (ii) leaves at most one index of the embedded matrix in
the two principal submatrices in \eqref{det:sum}. Its diagonal
entry, if present, is \(1\). Both submatrices are therefore upper
triangular. The product of their determinants is \(-1\) precisely
when \(v\ne\tau\) and \(g\notin[j,i]\). In all cases this product
is \(\tau c_{ij}\). Multiplying \eqref{det:sum} by \(\tau\) now
gives \eqref{det:signed}.
\end{IEEEproof}

In Example~\ref{det:ex25}, take \(m=0\), \(m'=6\),
\(v=1\), \(\tau=-1\), and \(g=3\). Since \(3\notin[4,6]\) and
\(3\in[1,5]\), we have \(c_{64}=1\) and \(c_{51}=-1\). Thus
\(-\det B'_6=1-(2^3-2^5)=25\).

One restriction on the sign will be useful. If \(v\ne\tau\) and
\(i=j+1\), then \(c_{ij}=-\tau\). Indeed, \(g\in[j,i]\) would
give \(g=j\) or \(g=i\), so that \((g,g)\) and \((i,j)\) would
share a column or a row.
\section{Construction of Binary Ring FCSRs}\label{sec:alg}

\subsection{The Non-Adjacent Form and Its Segments}\label{alg:naf}

Write the non-adjacent form~\cite{hankerson} of a positive integer
$q$ as $\operatorname{NAF}(q)=(q_n,\ldots,q_0)$, where
\begin{equation}\label{alg:expansion}
\begin{aligned}
 q&=\sum_{i=0}^n q_i2^i,\qquad q_n=1,\quad q_i\in\{-1,0,1\},\\
 q_iq_{i+1}&=0\qquad (0\le i<n).
\end{aligned}
\end{equation}
Starting with $x_0=q$, compute, for $x_i>0$,
\[
 q_i=(x_i\bmod 2)(2-(x_i\bmod 4)),\qquad
 x_{i+1}=(x_i-q_i)/2.
\]
Stop at the first $n$ for which $x_{n+1}=0$.

\begin{proposition}\label{alg:nafprop}
This procedure gives the unique representation
\eqref{alg:expansion}. For odd $q\ge 3$, the leading exponent is
\begin{equation}\label{alg:order}
 n=\left\lfloor\log_2(3q/2)\right\rfloor\in\{L-1,L\}.
\end{equation}
\end{proposition}
\begin{IEEEproof}
If $x_i$ is even, then $q_i=0$. If $x_i$ is odd, then
$q_i=\pm1$ and the next digit must vanish. Hence
$4\mid(x_i-q_i)$, which determines $q_i$ uniquely and makes
$x_{i+1}$ even. The positive $x_i$ decrease strictly, and the last
nonzero digit is $1$. This proves existence and uniqueness.
By non-adjacency,
\[
 |q-2^n|<2^{n-2}(1+4^{-1}+4^{-2}+\cdots)=2^n/3.
\]
Thus $2^n<3q/2<2^{n+1}$. Since $q<3q/2<2q$,
\eqref{alg:order} follows.
\end{IEEEproof}

We take $n$ as the order of the matrix. Since $q$ is odd and
$q\ge 3$, we have $q_0=\pm1$ and $q_1=q_{n-1}=0$.
We call the nonzero terms other than $q_0$ and $2^n$ the
\emph{intermediate terms}. List their exponents in increasing order,
\[
 \{p_1,\ldots,p_N\}=\{j\in[2,n-2]:q_j\ne0\},
 \quad p_1<\cdots<p_N.
\]
Two consecutive terms belong to the same \emph{segment} if
$p_{j+1}-p_j=2$. A gap of at least three starts a new segment.
For a segment of $k$ terms with first exponent $e$, write
\[
\begin{aligned}
 f&=e+2k-2, &s_i&=q_{e+2i}\quad(0\le i<k),\\
 s&=(s_0,\ldots,s_{k-1}), &\tau&=s_{k-1},\qquad
 S=\sum_{i=0}^{k-1}s_i2^{e+2i}.
\end{aligned}
\]
Thus $f$ is its last exponent, $\tau$ its last sign, and $S$ its
sum. Denote the segment sums in order by $S_1,\ldots,S_r$, with
$r=0$ if $N=0$. By \eqref{det:close}, our task is to select
the feedback positions of Definition~\ref{det:def} so that
\begin{equation}\label{alg:target}
\begin{aligned}
 q&=2^n+S_1+\cdots+S_r+q_0,\\
 \det\overline B&=2^n-q=-q_0-S_1-\cdots-S_r.
\end{aligned}
\end{equation}
The number of intermediate terms and the first segment determine
which of the following three cases applies.
\begin{itemize}
\item \emph{Case I.} $N=0$. No extension is needed.
\item \emph{Case II.} $N>0$, $e=2$, and $s_i=q_0$ for every
$i$ in the first segment. We construct a first block and
extend it for the remaining terms.
\item \emph{Case III.} $N>0$ and either $e\ge3$ or some $s_i=-q_0$
in the first segment. We construct the first block directly
from this segment and extend it one segment at a time.
\end{itemize}

The distinction at $e=2$ comes from the sign of the shortest
interval in Corollary~\ref{det:extension}. For the first
extension we would take $m=0$, $D_0=1$, and $v=-q_0$.
In Case II, $\tau=q_0\ne v$.
As observed in Section~\ref{sec:signed}, an interval of length two
then has coefficient $-\tau$. The first term $q_0\cdot 2^2$ requires
the opposite coefficient, which motivates the separate initialization.

\subsection{The Main Algorithm}\label{alg:overview}

Algorithm~\ref{alg:main} skips the loop in Case~I, calls
$\mathrm{Init}$ for the first block in Case~II, and calls
$\mathrm{Extend}$ directly in Case~III. Each subsequent extension
incorporates one segment. Line~17 forms $\overline B$ of order $n$
and sets $b_{n1}=-2$.

The pair $(m,\mathcal{E})$ records the current order and local
positions. Let $\varepsilon=-q_0$ and let $P_\lambda$ be the sum
of the first $\lambda$ intermediate terms, with $P_0=0$. Initially
$m=0$, $D_0=1$, and $v=\varepsilon$. When processing a segment
of sum $S=P_{\lambda+k}-P_\lambda$, we use
Corollary~\ref{det:extension} to pass from order $m$ to order $m'$
while maintaining the signed determinant identity
\begin{equation}\label{alg:invariant}
\begin{aligned}
 vD_m&=\varepsilon-P_\lambda,\\
 \tau\det B'_{m'}&=vD_m-S=\varepsilon-P_{\lambda+k}.
\end{aligned}
\end{equation}
The new state has order $m'$ and sign $\tau$.

\begin{procedure}[t]{Direct construction of a binary ring FCSR}{alg:main}
\begin{algorithmic}[1]
\REQUIRE An odd integer $q\ge3$.
\ENSURE The matrix $B$ and the transition matrix $A$.
\STATE Compute $\operatorname{NAF}(q)=(q_n,\ldots,q_0)$ as in Section~\ref{alg:naf}.
\STATE List $p_1<\cdots<p_N$ and set $p_{N+1}\gets+\infty$.
\STATE $(m,\mathcal{E},v,\lambda)\gets(0,\varnothing,-q_0,0)$
\WHILE{$\lambda<N$}
\STATE $e\gets p_{\lambda+1}$, $k\gets1$
\STATE \textbf{while} $p_{\lambda+k+1}=p_{\lambda+k}+2$ \textbf{do} $k\gets k+1$
\STATE $s\gets(q_e,q_{e+2},\ldots,q_{e+2k-2})$
\IF{$\lambda=0$ and $e=2$ and $s_0=\cdots=s_{k-1}=q_0$}
\STATE $(m,\mathcal{E},v,\lambda)\gets\mathrm{Init}(k,\operatorname{NAF}(q))$
\hfill (Alg.~\ref{alg:init})
\ELSE
\STATE $(m,\mathcal{E},v)\gets\mathrm{Extend}(m,\mathcal{E},v,e,s)$
\hfill (Alg.~\ref{alg:extend})
\STATE $\lambda\gets\lambda+k$
\ENDIF
\ENDWHILE
\STATE \textbf{if} $v=-1$ \textbf{then} $\mathcal{E}\gets \mathcal{E}\cup\{(m+1,m+1)\}$
\STATE \textbf{if} $\mathcal{E}=\varnothing$ \textbf{then} $\mathcal{E}\gets\{(1,1),(2,2)\}$
\STATE $B\gets B_n(\mathcal{E})$, then $b_{n1}\gets-2$
\STATE \textbf{return} $(B,(I_n-B)/2)$
\end{algorithmic}
\end{procedure}

On termination of the loop, $vD_m=\varepsilon-P_N=2^n-q$.
Line~15 corrects the sign if necessary. If the ring shift alone
would suffice, line~16 changes two diagonal entries. Their product
is still $1$, and both maximum weights of $A$ are then two.
For sparse output, return $(n,\mathcal{E})$ after line~16.

The next three examples follow Algorithm~\ref{alg:main}.
Line~1 gives the NAF from high to low, and line~2 lists the
intermediate exponents in increasing order.

\begin{example}[Case I]\label{ex:31}
For $q=31$, line~1 gives
\[
 \operatorname{NAF}(31)=(1,0,0,0,0,-1).
\]
Since $31=2^5-1$, we have $n=5$, $q_0=-1$, and $N=0$.
After line~3, $\lambda=N=0$, so the loop is skipped. Since $v=1$,
line~15 leaves $\mathcal{E}$ empty. Line~16 takes $\mathcal{E}=\{(1,1),(2,2)\}$,
so $\det\overline B=(-1)^2=1$. Line~17 sets $b_{51}=-2$,
giving $\det B=1-2^5=-31$.
\end{example}

\begin{example}[Case II]\label{ex:619}
For $q=619$, line~1 gives
\[
 \operatorname{NAF}(619)=(1,0,1,0,0,-1,0,-1,0,-1).
\]
Here $n=9$, $q_0=-1$, and line~2 gives $(p_1,p_2,p_3)=(2,4,7)$.
The gaps are two and three, so lines~5--7 yield two segments,
\[
 619=-1+\underbrace{(-2^2-2^4)}_{S_1=-20}
       +\underbrace{2^7}_{S_2=128}+2^9.
\]
For the first segment, $(e,f,k)=(2,4,2)$ and $s=(-1,-1)$.
Since $\lambda=0$ and $s_0=s_1=q_0$, line~9 calls
Algorithm~\ref{alg:init}, giving
\[
 (m,v,\lambda)=(5,1,2),\qquad \det B_5=1-S_1=21.
\]
For the second segment, $e=f=7$, $k=1$, and $s=(1)$.
Line~11 calls Algorithm~\ref{alg:extend} and line~12 increments
$\lambda$ by one. Thus
\[
 (m,v,\lambda)=(7,1,3),\quad \det B_7=21-S_2=-107.
\]
Now $\lambda=N$ and $v=1$. Line~17 pads the matrix to order
nine and sets $b_{91}=-2$, giving $\det B=-107-2^9=-619$.
\end{example}

\begin{example}[Case III]\label{ex:651}
For $q=651$, line~1 gives
\[
 \operatorname{NAF}(651)=(1,0,1,0,0,1,0,-1,0,-1).
\]
Only $q_4$ differs from Example~\ref{ex:619}. Again $n=9$,
$q_0=-1$, and $(p_1,p_2,p_3)=(2,4,7)$. Lines~5--7 give the same
two groups of exponents, but the first two signs now differ,
\[
 651=-1+\underbrace{(-2^2+2^4)}_{S_1=12}
       +\underbrace{2^7}_{S_2=128}+2^9.
\]
For the first segment, $(e,f,k)=(2,4,2)$ and $s=(-1,1)$.
Since $s_1\ne q_0$, line~11 calls Algorithm~\ref{alg:extend}
with $m=0$ and $\mathcal{E}=\varnothing$. After line~12,
\[
 (m,v,\lambda)=(4,1,2),\qquad \det B_4=1-S_1=-11.
\]
For the second segment, $e=f=7$, $k=1$, and $s=(1)$.
Lines~11--12 give
\[
 (m,v,\lambda)=(7,1,3),\quad
 \det B_7=-11-S_2=-139.
\]
Line~17 pads the matrix to order nine and sets $b_{91}=-2$,
giving $\det B=-139-2^9=-651$.
\end{example}

When the first segment in Case II has length one, line~9 may
incorporate further terms. If $\lambda<N$, the next segment starts
at $p_{\lambda+1}$. In any of the three cases, if $v=-1$ at loop
exit, line~15 appends a negative diagonal entry to reverse the sign
of the determinant.

\subsection{Rewriting Powers and Pairing Coordinates}\label{alg:coordinates}

To subtract $S$ in~\eqref{alg:invariant}, Algorithm~\ref{alg:digits}
first rewrites $S$ as a sum of powers of two with signs allowed by
Corollary~\ref{det:extension}. Algorithm~\ref{alg:pair} then assigns
distinct row indices and distinct column indices to these powers.
For instance, the first segment in Example~\ref{ex:651} has
$v=\tau=1$, so all the coefficients must be $1$. We therefore
write $-2^2+2^4=2^2+2^3$.

Set $d=1$ if $m=e-2\ge2$ and $d=0$ otherwise. Let
$a=(a_0,\ldots,a_{k-1})\in\{0,1\}^k$. If $v=\tau$, set
$c_i=\tau$ for all $i$. If $v\ne\tau$, set $c_i=-\tau$ for $i<t$
and $c_i=\tau$ for $i\ge t$. Algorithm~\ref{alg:digits} chooses
$t$ and $a$ to satisfy
\begin{equation}\label{alg:power}
\begin{aligned}
 \delta&=t+d-\sum_{i=0}^{k-1}a_i\in\{0,1\},\\
 S&=\sum_{i=0}^{k-1}c_i2^{e+2i-a_i}.
\end{aligned}
\end{equation}
The new order is $f+\delta$. When $v\ne\tau$, the coordinate $t$
on one side must remain free for the negative diagonal entry.

The two choices of exponents in \eqref{alg:power} follow from
$-2^j+2^{j+2}=2^j+2^{j+1}$ and its negative. Whenever $s_i\ne c_i$,
we choose the signs so that $c_{i+1}=c_i$ and halve the next
power by setting $a_{i+1}=1$. The location of the sign change
also controls the number of halvings. Algorithm~\ref{alg:digits}
chooses it so that $\delta$ is zero or one.

\begin{procedure}[t]{$\mathrm{Digits}(s,v,d)$}{alg:digits}
\begin{algorithmic}[1]
\REQUIRE A sign sequence $s$ of length $k\ge1$, $v\in\{-1,1\}$, $d\in\{0,1\}$.
\ENSURE The parameters $t,a,\delta$ in~\eqref{alg:power}.
\STATE $\tau\gets s_{k-1}$, $z\gets|\{i:s_i=-\tau\}|$
\IF{$v=\tau$}
\STATE $t\gets z-d$, $c_i\gets\tau$ for all $i$
\ELSE
\STATE $j\gets\lfloor(z+1-d)/2\rfloor$, $t\gets0$
\STATE \textbf{if} $j>0$ \textbf{then} set $t$ one index past the $j$th $-\tau$ in $s$
\STATE $c_i\gets-\tau$ for $0\le i<t$, $c_i\gets\tau$ for $t\le i<k$
\ENDIF
\STATE $a\gets(0,\ldots,0)$ of length $k$
\STATE \textbf{for} $i=0,\ldots,k-2$ \textbf{do} \textbf{if} $s_i\ne c_i$ \textbf{then} $a_{i+1}\gets1$
\STATE $\delta\gets t+d-\sum_{i=0}^{k-1}a_i$
\STATE \textbf{return} $(t,a,\delta)$
\end{algorithmic}
\end{procedure}

Algorithm~\ref{alg:pair} assigns a pair $(X_i,Y_i)$ to each $a_i$
so that the $X_i$ are distinct, the $Y_i$ are distinct, and
\[
 X_i+Y_i=2i+1-a_i,\qquad 0\le i<k.
\]
Write $a[l:r]=(a_l,\ldots,a_r)$, with $a[l:r]$ empty when $l>r$.
Substrings and returned sequences are indexed from zero.
An empty sum is zero. For $k=0$, line~2 returns the empty sequence.
When $u<k$, the two recursive calls have lengths $u$ and $k-u-1$,
both strictly less than $k$.

\begin{procedure}[t]{$\mathrm{Pair}(a)$}{alg:pair}
\begin{algorithmic}[1]
\REQUIRE A binary string $a$ of length $k\ge0$.
\ENSURE The sequence $((X_i,Y_i))_{i=0}^{k-1}$.
\STATE $u\gets\sum_{i=0}^{k-1}a_i$
\STATE \textbf{if} $u=k$ \textbf{then return} $((i,i))_{i=0}^{k-1}$
\STATE $l\gets\sum_{i=0}^{u-1}a_i$, $r\gets\sum_{i=u+1}^{k-1}a_i$
\STATE $((F_i,G_i))_{i=0}^{u-1}\gets\mathrm{Pair}(a[0:u-1])$
\STATE $Q\gets\mathrm{Pair}(a[u+1:k-1])$
\STATE \textbf{for} $i=0,\ldots,u-1$ \textbf{do} $(X_i,Y_i)\gets(G_i,F_i)$
\STATE $(X_u,Y_u)\gets(l,u+1+r)$
\STATE \textbf{for} $i=u+1,\ldots,k-1$ \textbf{do} $(X_i,Y_i)\gets Q_{i-u-1}+(u+1,u+1)$
\STATE \textbf{return} $((X_i,Y_i))_{i=0}^{k-1}$
\end{algorithmic}
\end{procedure}

\subsection{Extending the Matrix by One Segment}\label{alg:extension}

Algorithm~\ref{alg:extend} implements line~11 of
Algorithm~\ref{alg:main}. It constructs $B'_{m'}$ of order
$m'=f+\delta$ using the coordinate pairs from
Section~\ref{alg:coordinates}. It starts with the empty matrix
of order $m'$ and embeds $B_m$ only if $m>0$. The aim
is to obtain $\tau\det B'_{m'}=vD_m-S$.

For $m\ge2$, the \emph{left side is available} if
$(1,1)\notin\mathcal{E}$ and column~2 contains no position in $\mathcal{E}$.
The \emph{right side is available} if $(m,m)\notin\mathcal{E}$ and
row~$m-1$ contains no position in $\mathcal{E}$.
For $e\ge2$, $v\in\{-1,1\}$, and a nonempty sign sequence
$s$, the algorithm requires one of the following conditions.
\begin{itemize}
\item[(i)] $m\le e-3$.
\item[(ii)] $m=0$, $e=2$, and $s_i=v$ for some $i$.
\item[(iii)] $m=e-2\ge2$ and at least one side is available.
\end{itemize}
In (iii), set $d=1$ and take $\ell=1$ if the left side is available
and $\ell=0$ otherwise. In (i) and (ii), take $d=\ell=0$.
Use the notation
\[
 \mathcal{E}+u=\{(i+u,j+u):(i,j)\in \mathcal{E}\}.
\]
The symbol $\Vert$ denotes concatenation, and $0^d$ and $1^\delta$
denote strings of $d$ zeros and $\delta$ ones, respectively.

Let $w_X$ and $w_Y$ denote the widths assigned to the two coordinate
sequences. Algorithm~\ref{alg:extend} assigns one sequence to the
left and the other to the right. Denote the left width by $b$.
Measure $x_i$ to the left from column $b$ and $y_i$ downwards from
row $b+e-2$. The additional position for term $i$ is
\begin{equation}\label{alg:position}
 (b+e-2+y_i,\,b-x_i),\qquad 0\le i<k.
\end{equation}
The row index minus the column index plus one is then
$e-1+x_i+y_i=e+2i-a_i$, the exponent in~\eqref{alg:power}.

\begin{procedure}[t]{$\mathrm{Extend}(m,\mathcal{E},v,e,s)$}{alg:extend}
\begin{algorithmic}[1]
\REQUIRE $(m,\mathcal{E})$, $v$, $e$, and $s$ satisfying (i), (ii), or (iii).
\ENSURE The updated triple $(m',\mathcal{E}',\tau)$.
\STATE $k\gets|s|$, $f\gets e+2k-2$, $\tau\gets s_{k-1}$, $d\gets0$, $\ell\gets0$
\STATE \textbf{if} $m=e-2\ge2$ \textbf{then} set $d\gets1$ and, if the left side is available, $\ell\gets1$
\STATE $(t,a,\delta)\gets\mathrm{Digits}(s,v,d)$, $Q\gets\mathrm{Pair}(0^d\Vert a\Vert1^\delta)$
\hfill (Algs.~\ref{alg:digits}, \ref{alg:pair})
\STATE \textbf{for} $i=-d,\ldots,k-1+\delta$ \textbf{do} $(X_i,Y_i)\gets Q_{i+d}-(d,d)$
\STATE $(w_X,w_Y)\gets(k,k+1)$
\IF{$\delta=1$}
\STATE \textbf{if} $X_k=k$ \textbf{then} $w_Y\gets k+2$ \textbf{else} $w_X\gets k+1$
\ENDIF
\IF{$d=0$ or $Y_{-1}=\ell-1$}
\STATE $(x,y,b)\gets(Y,X,w_Y)$, $g\gets b-t$
\ELSE
\STATE $(x,y,b)\gets(X,Y,w_X)$, $g\gets b+e-2+t$
\ENDIF
\STATE $\mathcal{E}'\gets \mathcal{E}+(b-\ell)$
\STATE \textbf{for} $i=0,\ldots,k-1$ \textbf{do} $\mathcal{E}'\gets \mathcal{E}'\cup\{(b+e-2+y_i,b-x_i)\}$
\STATE \textbf{if} $v\ne\tau$ \textbf{then} $\mathcal{E}'\gets \mathcal{E}'\cup\{(g,g)\}$
\STATE \textbf{return} $(f+\delta,\mathcal{E}',\tau)$
\end{algorithmic}
\end{procedure}

Line~9 does not access $Y_{-1}$ when $d=0$. If $m>0$, line~14
shifts the local positions so that
\[
 B'_{m'}[b-\ell+1:b-\ell+m]=B_m.
\]
For $m=0$, line~14 simply gives $\mathcal{E}'=\varnothing$.
Line~15 uses only the $k$ pairs corresponding to the original string $a$.

\emph{Example~\ref{ex:651} continued.}
For the first segment of $q=651$, $e=2$, $a=(0,1)$, and $d=\delta=0$.
Since $\mathrm{Pair}(a)=((1,0),(0,2))$, we have $b=3$, $x=Y$, and
$y=X$. Equation~\eqref{alg:position} gives $(4,3)$ and $(3,1)$,
so $\det B_4=1-2^2-2^3=-11$.

\subsection{Initialization in Case II}\label{alg:initialization}

The first segment in Case II fails condition (ii) of
Section~\ref{alg:extension}. At line~9 of Algorithm~\ref{alg:main},
Algorithm~\ref{alg:init} constructs a first block $B_m$ satisfying
$vD_m=\varepsilon-P_\lambda$. If terms remain, this block
must also meet the conditions for the next extension.

Here $e=2$ and $s_0=\cdots=s_{k-1}=q_0$. For $k\ge2$,
\[
 \varepsilon-P_k=\varepsilon(1+4+\cdots+4^k).
\]
Algorithm~\ref{alg:run} gives $\det B_{2k+1}=\sigma(1+4+\cdots+4^k)$.
Thus we set $v=\varepsilon\sigma$ and $\lambda=k$.

\begin{procedure}[t]{$\mathrm{Run}(k)$}{alg:run}
\begin{algorithmic}[1]
\REQUIRE An integer $k\ge2$.
\ENSURE The additional positions $\mathcal{E}$ of $B_{2k+1}$ and the sign $\sigma$.
\IF{$k\bmod2=0$}
\STATE $r\gets k/2$, $((X_i,Y_i))_{i=0}^{r-1}\gets\mathrm{Pair}(0\Vert1^{r-1})$
\hfill (Alg.~\ref{alg:pair})
\STATE $\mathcal{E}\gets\{(r+Y_i,r-X_i):0\le i<r\}$
\STATE \textbf{return} $(\{(k+1,1)\}\cup(\mathcal{E}+(k+1)),1)$
\ENDIF
\STATE \textbf{if} $k=3$ \textbf{then return} $(\{(2,1),(4,2),(7,3)\},1)$
\STATE $(\mathcal{E},\sigma')\gets\mathrm{Run}((k-1)/2)$
\STATE \textbf{return} $(\mathcal{E}\cup\{(k+2,k+2),(2k+1,k+1)\},-\sigma')$
\end{algorithmic}
\end{procedure}

For $k=1$, we have $\varepsilon-P_1=5\varepsilon$. To leave
enough rows and columns for the next extension, the first block
may also account for several subsequent terms. Define
\[
 \rho(j)=
 \begin{cases}
   \varepsilon q_j,&2\le j\le n-2,\\
   0,&\text{otherwise},
 \end{cases}
 \quad
 \mathcal{G}=\{(2,2),(3,1),(5,4)\}.
\]
Thus $\rho(j)$ excludes the leading and constant terms.

\begin{procedure}[t]{$\mathrm{Init}(k,\operatorname{NAF}(q))$}{alg:init}
\begin{algorithmic}[1]
\REQUIRE The first segment length $k$ in Case II and $\operatorname{NAF}(q)$.
\ENSURE The initial state $(m,\mathcal{E},v,\lambda)$.
\STATE $\varepsilon\gets-q_0$
\IF{$k\ge2$}
\STATE $(\mathcal{E},\sigma)\gets\mathrm{Run}(k)$ \hfill (Alg.~\ref{alg:run})
\STATE \textbf{return} $(2k+1,\mathcal{E},\varepsilon\sigma,k)$
\ENDIF
\IF{$\rho(5)=\rho(6)=0$}
\STATE \textbf{if} $\varepsilon=1$ \textbf{then return} $(4,\{(2,1),(3,2),(4,3)\},1,1)$
\STATE \textbf{return} $(4,\{(2,1),(3,3),(4,2)\},1,1)$
\ENDIF
\STATE \textbf{if} $\rho(5)=1$ \textbf{then return} $(5,\mathcal{G},-\varepsilon,2)$
\STATE \textbf{if} $\rho(5)=-1$ \textbf{then} $(h,\lambda)\gets(6,2)$ \textbf{else} $(h,\lambda)\gets(5,1)$
\STATE $\alpha\gets\rho(h+1)$, $\beta\gets0$, $\gamma\gets0$
\STATE \textbf{if} $\alpha\ne0$ \textbf{then} $\beta\gets\rho(h+3)$
\STATE \textbf{if} $\alpha=\beta=-1$ \textbf{then} $\gamma\gets\rho(h+5)$
\STATE $\lambda\gets\lambda+|\alpha|+|\beta|+|\gamma|$
\STATE $U\gets(1-2\alpha-8\beta-32\gamma)2^h-27$
\STATE Find $(m,\mathcal{E})$ in Table~\ref{tab:init} using $h$ and $(\alpha,\beta,\gamma)$.
\STATE \textbf{return} $(m,\mathcal{E},\varepsilon\operatorname{sgn}(U),\lambda)$
\end{algorithmic}
\end{procedure}

\emph{Example~\ref{ex:619} continued.}
For $q=619$, $k=2$. Algorithm~\ref{alg:run} takes $r=1$ and gives
$\mathcal{E}=\{(3,1),(5,4)\}$. By~\eqref{det:recurrence}, the initial
determinant is $\det B_5=(1-2^3)(1-2^2)=21$.

\begin{table*}[t]
\centering
\caption{Initial blocks for a one-term first segment and subsequent terms in Case II}
\label{tab:init}
\footnotesize
\renewcommand{\arraystretch}{1.12}
\begin{tabular}{@{}cclc@{}}
\toprule
$(\alpha,\beta,\gamma)$ & $m$ & $\mathcal{E}$ & $D_m=|U|$\\
\midrule
$(0,0,0)$ & $6$ & $\{(2,1),(4,2),(6,3)\}$ & $37$\\
$(1,0,0)$ & $h+2$ & $\mathcal{G}\cup\{(m,3)\}$ & $Z+27$\\
$(-1,0,0)$ & $h+2$ & $\{(4,1),(5,3),(m,h+1)\}\cup \mathcal{H}_h$ & $3Z-27$\\
$(-1,1,0)$ & $h+3$ & $\mathcal{G}\cup\{(m-2,3),(m,5)\}$ & $5Z+27$\\
$(1,-1,0)$ & $h+3$ & $\{(3,1),(4,3),(5,2),(m,4)\}$ & $7Z-27$\\
$(1,1,0)$ & $h+3$ & $\{(2,2),(3,1),(m-2,m-3),(m,4)\}$ & $9Z+27$\\
$(-1,-1,0)$ & $h+3$ & $\{(3,2),(4,1),(5,3),(m-1,4),(m,5)\}$ & $11Z-27$\\
$(-1,-1,1)$ & $h+5$ & $\{(3,2),(h,1),(h+2,h+2),(h+3,h+1),(m,4)\}$ & $21Z+27$\\
$(-1,-1,-1)$ & $h+5$ & $\{(4,2),(5,1),(h+2,h-1),(h+3,h+2),(m,6)\}$ & $43Z-27$\\
\bottomrule
\end{tabular}
\end{table*}

\subsection{Initial Positions for a One-Term First Segment in Case II}
\label{alg:cases}

When the first segment consists only of $q_0\cdot2^2$, the
subsequent digits determine the block $(m,\mathcal{E})$ in
line~17 of Algorithm~\ref{alg:init}.

If a second intermediate term exists, then $p_2\ge5$.
Lines~6--10 have already covered $\rho(5)=\rho(6)=0$ and
$\rho(5)=1$. Since $\rho(5)\rho(6)=0$, only two possibilities remain
at line~11.
\[
\begin{array}{c c c c}
\toprule
(\rho(5),\rho(6))&h&\text{Exponents included}&
 \varepsilon(\varepsilon-P_{h-4})\\
\midrule
(0,\pm1)&5&2&5=2^5-27\\
(-1,0)&6&2,5&37=2^6-27\\
\bottomrule
\end{array}
\]

Set $Z=2^h$. Read $\alpha=\rho(h+1)$. Read $\beta=\rho(h+3)$
only if $\alpha\ne0$, and $\gamma=\rho(h+5)$ only if
$\alpha=\beta=-1$. Unread values remain zero.
By non-adjacency, the terms included are precisely the first
$\lambda$ intermediate terms. Consequently,
\[
\begin{aligned}
 U&=\varepsilon(\varepsilon-P_\lambda)\\
  &=Z-27-\alpha2^{h+1}-\beta2^{h+3}-\gamma2^{h+5}.
\end{aligned}
\]
Choosing $\det B_m=|U|$ and
$v=\varepsilon\operatorname{sgn}(U)$ gives
$vD_m=\varepsilon-P_\lambda$. Table~\ref{tab:init}
lists the required positions, where $\mathcal{H}_5=\varnothing$ and
$\mathcal{H}_6=\{(6,2)\}$.

If $\alpha=0$, necessarily $h=6$, giving the first row.
For $\alpha\ne0$ and $\beta=0$, there are two choices.
If both $\alpha$ and $\beta$ are nonzero, there are four sign
pairs with $\gamma=0$. Only $(-1,-1)$ also allows $\gamma=\pm1$.
This accounts for all $1+2+4+2=9$ rows.

For instance, $q=91=2^7-2^5-2^2-1$ gives $\rho(5)=-1$,
$h=6$, and $(\alpha,\beta,\gamma)=(0,0,0)$. The first row gives
$m=6$ and $\mathcal{E}=\{(2,1),(4,2),(6,3)\}$. Although $k=1$, both $-2^2$
and $-2^5$ are included, so $\lambda=2$. Padding to order seven and
setting $b_{71}=-2$ give $\det B=37-2^7=-91$.
\section{Correctness of the Construction}\label{sec:proof}

We prove \eqref{alg:invariant} and show that each step leaves
enough rows and columns for the next segment.

\subsection{Powers of Two and Coordinate Pairs}

\begin{lemma}\label{lem:digits}
Algorithm~\ref{alg:digits} gives $-1\le t<k$ and
$\delta\in\{0,1\}$, and satisfies \eqref{alg:power}.
\end{lemma}
\begin{IEEEproof}
Since $s_{k-1}=\tau$, the number $z$ of signs opposite to $\tau$
is at most $k-1$. For $v=\tau$, we have $t=z-d$. For $v\ne\tau$,
the integer $j=\lfloor(z+1-d)/2\rfloor$ satisfies $0\le j\le z$.
In this latter case $t=0$ or $t$ is one more than the index of
an occurrence of $-\tau$ before the last term. This proves the
bounds on $t$.

In both cases $c_{k-1}=s_{k-1}$. If the $c_i$ change sign,
then $s_{t-1}=c_{t-1}=-\tau$. Consequently, whenever $s_i\ne c_i$,
we have $i+1<k$ and $c_{i+1}=c_i$. In the sum
$\sum_{i=0}^{k-1}c_i2^{e+2i}$, lowering the exponent of term
$i+1$ by one changes the sum by
\[
 -c_{i+1}2^{e+2i+1}=(s_i-c_i)2^{e+2i}.
\]
Each mismatch changes a different exponent. Adding these changes
gives precisely the sum $S$ in \eqref{alg:power}.

For $v=\tau$, the number of changes is $z$, giving $\delta=0$.
For $v\ne\tau$, exactly $j$ of the first $t$ signs are $-\tau$.
Hence there are $t-j$ mismatches before $t$ and $z-j$ from $t$
onward. It follows that
\[
 \delta=t+d-(t-j)-(z-j)=2j-z+d\in\{0,1\}.
\]
\end{IEEEproof}

\begin{lemma}\label{lem:pair}
For a binary string $a$ of length $k$ and weight $u$,
Algorithm~\ref{alg:pair} gives
\begin{equation}\label{proof:pair}
\begin{aligned}
 \{X_i\}&=[0,k-1], & \{Y_i\}&=[0,k]\setminus\{u\},\\
 X_i+Y_i&=2i+1-a_i, & Y_i<u&\iff i<u,
\end{aligned}
\end{equation}
where the indices range over $0\le i<k$.
\end{lemma}
\begin{IEEEproof}
We use induction on $k$. If $u=k$, including $k=0$, the
conclusion follows from $X_i=Y_i=i$. For $u<k$, let $l,r$ be
the numbers of ones strictly before and after index $u$,
respectively. Apply the induction hypothesis to the two
substrings. After exchanging the coordinates for $i<u$ and adding
$u+1$ to both coordinates for $i>u$, their ranges are
\[
\setlength{\arraycolsep}{3pt}
\begin{array}{c|cc}
 &\{X_i\}&\{Y_i\}\\ \hline
 i<u &[0,u]\setminus\{l\}&[0,u-1]\\
 i>u &[u+1,k-1]&[u+1,k]\setminus\{u+1+r\}.
\end{array}
\]
The pair $(l,u+1+r)$ at index $u$ fills both omitted values
and has sum $2u+1-a_u$ since $l+a_u+r=u$. For the other pairs,
the sum follows by induction, as the translation adds $2(u+1)$
to the sum for index $i-u-1$ in the second substring. The
ranges of $Y_i$ give the last assertion.
\end{IEEEproof}

\begin{corollary}\label{cor:extension}
The translated coordinates of Algorithm~\ref{alg:extend} satisfy
\begin{equation}\label{proof:ranges}
\begin{aligned}
 \{X_i\}&=[-d,k-1+\delta],\\
 \{Y_i\}&=[-d,k+\delta]\setminus\{t\},
\end{aligned}
\end{equation}
for $-d\le i\le k-1+\delta$. For the original $k$ terms,
\begin{equation}\label{proof:coordinates}
 X_i+Y_i=2i+1-a_i,\qquad Y_i<t\iff i<t.
\end{equation}
\end{corollary}
\begin{IEEEproof}
By \eqref{alg:power}, the padded string has weight
$\sum_i a_i+\delta=t+d$ and length $k+d+\delta$.
Apply Lemma~\ref{lem:pair} and subtract $d$ from each coordinate
and from each index.
\end{IEEEproof}

\subsection{Extension by One Segment}

\begin{lemma}\label{lem:extend}
Under the input conditions of Section~\ref{alg:extension},
Algorithm~\ref{alg:extend} returns a working block $B'_{m'}$
of order $m'=f+\delta$ satisfying
\begin{equation}\label{proof:extension}
 \tau\det B'_{m'}=vD_m-S.
\end{equation}
If $\delta=1$, at least one side of $B'_{m'}$ is available.
\end{lemma}
\begin{IEEEproof}
We first locate the new rows and columns. In \eqref{alg:position},
the left coordinate $x_i$ specifies a column, and the right
coordinate $y_i$ specifies a row. For $d=0$, the new columns are at most $b$ and the new rows
are at least $b+e-2$. If $m>0$, the old block on
$[b+1,b+m]$ lies strictly between these bounds.

For $d=1$, the extra initial zero gives
$X_{-1}+Y_{-1}=-1$. By \eqref{proof:ranges}, the pair is
$(0,-1)$ or $(-1,0)$. The orientation in
Algorithm~\ref{alg:extend} puts its zero on the chosen available
side, namely the left if $\ell=1$ and the right if $\ell=0$.
After this pair is removed, only that side can take the value
$-1$, and it cannot take the value $0$. For $\ell=1$, the old
block starts at $b$ and $x_i=-1$ uses its second column. For
$\ell=0$, the old block ends at $b+e-2$ and $y_i=-1$ uses its
penultimate row. In either case availability ensures that this
column or row is free. All other new columns and rows are
outside the block.

If $\delta=0$, \eqref{proof:ranges} gives $X_i\le k-1$ and
$Y_i\le k$. If $\delta=1$, the extra final one gives
$X_k+Y_k=2k$, so the only possibilities are
\[
\begin{array}{c|c|c}
 (X_k,Y_k)&(w_X,w_Y)&\text{unused coordinate}\\ \hline
 (k,k)&(k,k+2)&Y=k\\
 (k-1,k+1)&(k+1,k+1)&X=k-1 .
\end{array}
\]
Discarding this pair leaves $X_i<w_X$ and $Y_i<w_Y$
in both cases. The left width is $b$ and the right width is
$w_X+w_Y-b$. Thus the outer indices are $1$ and
\[
 \begin{aligned}
 b+e-2+(w_X+w_Y-b)-1
   &=e-3+(2k+1+\delta)\\
   &=f+\delta.
 \end{aligned}
\]
This calculation includes $e=2$, when the two sides share
index $b$.

For $0\le i<k$, put $\mathcal{I}_i=[b-x_i,b+e-2+y_i]$. By
\eqref{proof:coordinates} and $a_0=0$,
\[
 |\mathcal{I}_i|=e-1+x_i+y_i=e+2i-a_i\ge 2.
\]
Thus each position is strictly below the diagonal. Both
coordinate lists are injective by \eqref{proof:ranges}, so the
positions have distinct rows and distinct columns.

Suppose $v\ne\tau$. The extra diagonal position $(g,g)$ uses
coordinate $t$ on the $Y$ side. Here $0\le t<k$ and no $Y_i$
equals $t$. If $d=1$ and $t=0$, the initial pair must be
$(0,-1)$ because the $Y$ list omits $0$. Hence the $Y$ side is
opposite the chosen available side, and its coordinate $0$ is
outside the old block. If $e=2$, the input conditions imply
$d=0$ and some $s_i=v=-\tau$. Thus $z\ge1$, $j\ge1$ and
$t>0$. In particular $g\ne b$ in this case. In all cases
$(g,g)$ lies outside the old block. It cannot use a coordinate
from the opposite side, since the two sides are disjoint for
$e\ge3$ and meet only at $b$ for $e=2$.

When $\delta=1$, the unused coordinate in the table is the
second index from the outer end of its side. The $Y$ coordinate
$k$ cannot be used by $(g,g)$ since $t<k$, and no diagonal
position is added on the $X$ side. The outermost diagonal entry
on the indicated side remains $1$. Indeed, both indices are
outside the old block and any overlap of the sides. To see this,
$k=1$ and $\delta=1$ force $d=1$, $v\ne\tau$ and $t=0$, so
$X_{-1}=0$ and the second row of the table cannot occur.
For $k\ge2$ both unused coordinates in the table are positive.
This proves availability.

It remains to determine the signs. If $e=2$ or $3$, all $\mathcal{I}_i$
contain $b$. If $e\ge4$, they all contain $[b+1,b+e-3]$ since
$x_i,y_i\ge-1$. For $m>0$, each interval contains the indices
of the old block, except
possibly for the endpoint on the chosen available side when
$d=1$. Its diagonal entry is $1$. Thus
Corollary~\ref{det:extension} applies. If $v=\tau$ all coefficients
are $\tau$. Otherwise, the placement of $g$ and
\eqref{proof:coordinates} give
\[
 g\notin \mathcal{I}_i\iff Y_i<t\iff i<t.
\]
Hence the coefficients are exactly the $c_i$ of
Algorithm~\ref{alg:digits}. By \eqref{det:signed} and
Lemma~\ref{lem:digits},
\[
 \tau\det B'_{m'}
 =vD_m-\sum_{i=0}^{k-1}c_i2^{e+2i-a_i}
 =vD_m-S.
\]
\end{IEEEproof}

\subsection{Correctness of the Initialization in Case II}

\begin{lemma}\label{lem:init}
In Case~II, Algorithm~\ref{alg:init} returns a working block
$B_m$ satisfying $vD_m=\varepsilon-P_\lambda$ with
$1\le\lambda\le N$. If $\lambda<N$, then
$p_{\lambda+1}\ge m+2$, with at least one side available in
the case of equality.
\end{lemma}
\begin{IEEEproof}
\emph{First segment of length $k\ge2$.}
Here $\lambda=k$ and $\varepsilon-P_k=\varepsilon R_k$, where
\[
 R_k=1+4+\cdots+4^k=(4^{k+1}-1)/3.
\]
We show by induction that Algorithm~\ref{alg:run} gives a matrix
of order $2k+1$ with determinant $\sigma R_k$ and with its
right side available.

For $k=2r$, the first $k+1$ indices give a block of determinant
$1-2^{k+1}$. In the trailing block of order $k$, the positions
$(r+Y_i,r-X_i)$ have distinct rows and distinct columns by
Lemma~\ref{lem:pair}. Their intervals all contain $r$ and have
lengths $2$ for $i=0$ and $2i+1$ for $1\le i<r$. By
Lemma~\ref{det:multiple}, this block has determinant
\[
 1-4-\sum_{i=1}^{r-1}2^{2i+1}=-\frac{2^{k+1}+1}{3}.
\]
The product of the two block determinants is $R_k$. The missing
$Y$ coordinate is $r-1$, so row $k-1$ of the trailing block has
no additional position.

For $k=3$, \eqref{det:recurrence} gives $D_2=-3$, $D_4=-11$,
and $D_7=-11-32(-3)=85=R_3$. Row $6$ is unused.
For odd $k\ge5$, the recursive call gives the first $k$ indices.
The two additional positions are in the last $k+1$ indices,
with distinct rows and columns, leaving row $2k$ unused.
This trailing block has one negative diagonal entry and a
lower left entry $-2$, hence determinant $-1-2^{k+1}$. The whole
matrix has determinant
\[
 -(1+2^{k+1})\sigma'R_{(k-1)/2}=-\sigma'R_k.
\]
In all three cases the last diagonal entry is $1$, proving the
induction claim. Algorithm~\ref{alg:init} takes $v=\varepsilon\sigma$.
The last exponent is $2k$, so the next one, if present, is at
least $2k+3=m+2$.

\emph{First segment of length one.}
Now $\varepsilon-P_1=5\varepsilon$, and any next intermediate
term has exponent at least $5$. If $\rho(5)=\rho(6)=0$,
the two matrices of order $4$ in Algorithm~\ref{alg:init} give
$(D_2,D_3,D_4)=(-3,-7,5)$ and $(-3,3,-5)$, respectively.
Thus $D_4=5\varepsilon$ and $v=1$. The next exponent is at
least $7$. If $\rho(5)=1$, the set $\mathcal{G}$ gives
\[
 (D_2,D_3,D_4,D_5)=(-1,-9,-9,27).
\]
With $\lambda=2$ this gives
$vD_5=-27\varepsilon=\varepsilon-P_2$. The right side is
available and any next exponent is at least $7$.

In the remaining cases we verify Table~\ref{tab:init}.
The initial contribution to $\varepsilon(\varepsilon-P_\lambda)$
before reading $\alpha,\beta,\gamma$ is $5$ for $h=5$ and
$5+32$ for $h=6$, hence $Z-27$ in both cases, with $Z=2^h$.
The digit at $h$ vanishes. The algorithm reads $\rho(h+1)$
and advances by two positions only after a nonzero digit.
Since a nonzero digit forces the next digit to vanish, none of
the first $\lambda$ intermediate terms is skipped. With the
updated $\lambda$,
\[
 U=\varepsilon(\varepsilon-P_\lambda)
   =(1-2\alpha-8\beta-32\gamma)Z-27.
\]
For $h\in\{5,6\}$ the row and column indices in each listed
set are separately distinct, and the last diagonal entry is
$1$. To verify $D_m=|U|$, we apply \eqref{det:recurrence}.

If $\alpha=0$, then $h=6$ and $D_6=-11-16(-3)=37$.
For $(\alpha,\beta)=(1,0)$, the value $D_2=-1$ for $\mathcal{G}$
gives $D_m=27+Z$. For $(-1,0)$, the first $h$ indices have
intersecting intervals of lengths $3,\ldots,h-1$, each length
occurring once. Hence $D_h=1-\sum_{i=3}^{h-1}2^i=9-Z$,
and the last two indices give $D_m=-3(9-Z)$.

If $\alpha\beta\ne0$ and $\gamma=0$, the last updates are
\[
\setlength{\arraycolsep}{3pt}
\begin{array}{c|l}
 (\alpha,\beta)&D_m\\ \hline
 (-1,1) &27+(1+9)Z/2=5Z+27\\
 (1,-1) &-27-(-7)Z=7Z-27\\
 (1,1) &(-9)(-3)-(-9)Z=9Z+27\\
 (-1,-1) &-27+(3+19)Z/2=11Z-27 .
\end{array}
\]
The first row uses $D_2,D_4$ of $\mathcal{G}$. The next two use
$D_3=-7$ and $D_3=-9$, respectively. The last uses
$D_3=-3$ and $D_4=-19$.

If $\gamma=1$, then $D_h=-Z-3$ and the next three indices give
a diagonal block of determinant $-9$. Since $D_3=-3$,
\[
 D_m=9(Z+3)+3\cdot 2^{h+2}=21Z+27.
\]
If $\gamma=-1$, then $D_4=-7$, $D_5=-39$, and
$D_{h-2}=9-2^{h-2}$ for $h=5,6$. Consequently,
\[
 \begin{aligned}
 D_m&=-39-16D_{h-2}+4\cdot39+39Z\\
    &=43Z-27.
 \end{aligned}
\]
This proves $D_m=|U|$ in every row. The choice
$v=\varepsilon\operatorname{sgn}(U)$ gives the claimed identity.

Finally, let $\lambda<N$. For $0,1,2,3$ nonzero entries of
$(\alpha,\beta,\gamma)$, respectively, the lower bounds on
$p_{\lambda+1}$ are
\[
 8,\qquad h+4,\qquad h+5,\qquad h+7.
\]
Indeed, in the first case the digit at $7$ vanishes, and in the
second the digit at $h+3$ vanishes. In the last two cases the
bounds follow from nonadjacency. Comparing with Table~\ref{tab:init}
gives $p_{\lambda+1}\ge m+2$. Only $(-1,-1,0)$ uses row
$m-1$. In this case $\rho(h+5)=0$ was checked explicitly, so
$p_{\lambda+1}\ge h+6=m+3$. In every other row the right side
is available.
\end{IEEEproof}

\subsection{Successive Extensions and the Final Determinant}

\begin{theorem}\label{thm:main}
For every odd integer $q\ge3$, Algorithm~\ref{alg:main} constructs
a binary transition matrix $A$ with $a_{i,i+1}=1$ for $1\le i<n$
and $a_{n1}=1$. Each row and each column contains at most two
ones, and both maximum weights are two. Moreover,
\begin{equation}\label{proof:main}
\begin{gathered}
 B=I_n-2A,\qquad \det B=-q,\\
 n=\lfloor\log_2(3q/2)\rfloor\le L .
\end{gathered}
\end{equation}
\end{theorem}
\begin{IEEEproof}
Initially $m=\lambda=0$, so $vD_0=\varepsilon=\varepsilon-P_0$.
In Case~I the loop is skipped. In Case~II,
Lemma~\ref{lem:init} gives the first equality in \eqref{alg:invariant} after
initialization and ensures that any remaining terms can be
processed starting at $p_{\lambda+1}$. In Case~III, either
$e\ge3$ and $m=0\le e-3$, or $e=2$ and some $s_i=\varepsilon=v$.
Thus the first extension meets the hypotheses of
Lemma~\ref{lem:extend}.

For any extension, \eqref{proof:extension} gives
\[
 \tau\det B'_{m'}=\varepsilon-P_\lambda-S
                    =\varepsilon-P_{\lambda+k}.
\]
If $\lambda+k<N$, maximality of the segment implies
$p_{\lambda+k+1}\ge f+3$. The new order is either $f$ or
$f+1$. In the latter case at least one side is available by
Lemma~\ref{lem:extend}. Thus the conditions for the next
extension hold in either case. Each iteration increases $\lambda$
by at least one without exceeding $N$, so the loop ends with
\[
 vD_m=\varepsilon-P_N=2^n-q.
\]

We check that the block fits within order $n$ and that
$(n,1)$ remains free.
If the loop ends with an extension, $m=f+\delta\le p_N+1$.
If it ends with initialization, a first segment of length
$k\ge2$ gives $m=2k+1=p_N+1$, and $\mathcal{G}$ gives $m=p_N=5$.
For the outputs from Table~\ref{tab:init}, the last processed
exponents for $0,1,2,3$ nonzero entries of
$(\alpha,\beta,\gamma)$ are $5,h+1,h+3,h+5$, respectively.
Again $m\le p_N+1$. In all these cases $p_N\le n-2$, so
$m\le n-1$. If $N=0$, then $m=0$. The only other case is
$m=4\le n$ with $v=1$ in lines~7--8 of Algorithm~\ref{alg:init}.
Neither set contains $(4,1)$. Thus $(n,1)\notin\mathcal{E}$
at loop exit.

It follows that whenever $v=-1$, position $(m+1,m+1)$ is
available within order $n$. Adding this position negates the
determinant by \eqref{det:recurrence}. If $\mathcal{E}$ is still empty,
the determinant after padding would be $1$. In this case
line~16 chooses $(1,1)$ and $(2,2)$, which are available since
$n\ge2$. The padded matrix is upper triangular with diagonal
product $(-1)^2=1$, so this step preserves its determinant.
Lines~15--16 affect only diagonal positions. Thus the full
matrix $\overline B=B_n(\mathcal{E})$ satisfies
\[
 \bar b_{n1}=0,\qquad \det\overline B=\varepsilon-P_N.
\]
Line~17 sets $b_{n1}=-2$. By \eqref{det:close},
\[
 \det B=\det\overline B-2^n=\varepsilon-P_N-2^n=-q.
\]
The prescribed ring positions give one $1$ in each row and
column of $A$. All additional positions are distinct from
these and have distinct row and column indices. Since $\mathcal{E}$ is
nonempty after line~16, at least one row and at least one column
contain two ones. This proves the weight assertions. The order bound follows from \eqref{alg:order}.
\end{IEEEproof}
\subsection{Attaining the Two Hardware Parameters}

\begin{corollary}\label{cor:exact}
For every odd \(q\geq3\), there exists a binary ring FCSR with
connection integer \(-q\), critical path length one, and fan-out
two. Its main register has \(\lfloor\log_2(3q/2)\rfloor\) cells.
\end{corollary}

\begin{IEEEproof}
By Theorem~\ref{thm:main}, the largest row and column weights
are both two. In the model of~\cite{matrix}, this gives
a critical path length of \(\lceil\log_2 2\rceil=1\) and a fan-out
of two. In particular, the construction applies also to
\(q=2^n-1\), for which the ring shift alone would have maximum
row and column weights equal to one.
\end{IEEEproof}

\section{Computational Complexity}\label{sec:complexity}

Since the ring shift is fixed, the register length \(n\) and the
feedback positions \(\mathcal{E}\) determine both \(A\) and \(B\).

\begin{theorem}\label{thm:complexity}
Algorithm~\ref{alg:main} computes \((n,\mathcal{E})\) in \(O(L)\)
time and \(O(L)\) space. Writing all entries of \(A\) and \(B\)
takes \(O(L^2)\) time.
\end{theorem}

\begin{IEEEproof}
A linear scan of the bits of \(q\) gives the NAF and its segments.
For a segment of \(k\) terms, Algorithm~\ref{alg:digits} takes
\(O(k)\) time. In Algorithm~\ref{alg:pair}, prefix sums give the
weight of each substring in constant time. Each recursive split
fixes one pair and leaves two disjoint substrings. Passing the
index range, offset and coordinate order to each call lets us
write each pair once. Algorithm~\ref{alg:extend} uses a common
offset for all previous positions and Boolean arrays for
availability tests. Thus each extension takes \(O(k)\) time.

Initialization takes \(O(k)\) time for a first segment of length
\(k\), since each recursive call in Algorithm~\ref{alg:run}
reduces the length by at least half. The segment lengths sum to
at most \(L\), giving \(O(L)\) time and space. Writing all
\(2n^2\) entries takes \(O(L^2)\) time since \(n\le L\).
\end{IEEEproof}

\section{A Construction Example}\label{sec:example}

Let \(q=1255\). Reading the digits from the highest exponent to
the lowest, we have
\[
\begin{aligned}
 \operatorname{NAF}(1255)&=(1,0,1,0,0,-1,0,1,0,0,-1),\\
 1255&=2^{10}+2^8-2^5+2^3-1.
\end{aligned}
\]
Thus \(L=11\), \(n=10\), and \(\varepsilon=1\).
The intermediate exponents in increasing order are \(3,5,8\).
The two segments have sums \(S_1=2^3-2^5\) and \(S_2=2^8\).
Since \(e=3\) for the first segment, Algorithm~\ref{alg:main}
starts in Case~III with \(m=0\), \(\mathcal{E}=\varnothing\),
and \(D_0=1\).

\emph{First extension.}
For \(s=(1,-1)\), we have \(v=1\), \(d=\ell=0\), and
\(\tau=-1\). Algorithm~\ref{alg:digits} gives \(t=1\),
\(a=(0,0)\), and \(\delta=1\). The pairs are
\[
 \mathrm{Pair}(0,0,1)=((1,0),(0,3),(2,2)).
\]
Algorithm~\ref{alg:extend} takes \(x=Y,\ y=X,\ b=4\), and
\(g=3\). By \eqref{alg:position} and the sign change, we obtain
\[
 \mathcal{E}=\{(6,4),(5,1),(3,3)\},\qquad (m,v)=(6,-1).
\]
The resulting block \(B_6\) is the matrix \(B'_6\) in
Example~\ref{det:ex25}. Thus \(D_6=-25\) and \(vD_6=25=1-S_1\).

\emph{Second extension.}
Now \(e=f=8\) and \(s=(1)\). Since \(m=e-2\) and the left
side is available, we take \(d=\ell=1\). Here \(t=0\),
\(a=(0)\), and \(\delta=1\). The input to
Algorithm~\ref{alg:pair} is again \((0,0,1)\). After translating
the pairs we obtain
\[
\begin{aligned}
 (X_{-1},Y_{-1})&=(0,-1),\\
 (X_0,Y_0)&=(-1,2),\qquad (X_1,Y_1)=(1,1).
\end{aligned}
\]
As \(Y_{-1}\ne\ell-1\), we take \(x=X,\ y=Y,\ b=1\), and
\(g=7\). The old positions do not move since \(b-\ell=0\).
The new positions are
\[
 (1+8-2+2,1-(-1))=(9,2),\qquad (7,7).
\]
We have \((m,v)=(9,1)\), and there are no terms left.

\emph{Final matrix.}
After padding \(B_9\) to order ten, we have
\[
 \mathcal{E}=\{(3,3),(5,1),(6,4),(7,7),(9,2)\}.
\]
Line~17 changes \(\bar b_{10,1}=0\) to \(b_{10,1}=-2\),
giving
\[
\setlength{\arraycolsep}{2.3pt}
 B=\begin{pmatrix}
 1&-2&0&0&0&0&0&0&0&0\\
 0&1&-2&0&0&0&0&0&0&0\\
 0&0&-1&-2&0&0&0&0&0&0\\
 0&0&0&1&-2&0&0&0&0&0\\
 -2&0&0&0&1&-2&0&0&0&0\\
 0&0&0&-2&0&1&-2&0&0&0\\
 0&0&0&0&0&0&-1&-2&0&0\\
 0&0&0&0&0&0&0&1&-2&0\\
 0&-2&0&0&0&0&0&0&1&-2\\
 -2&0&0&0&0&0&0&0&0&1
 \end{pmatrix}.
\]
For \(\overline B\), the recurrence \eqref{det:recurrence} gives
\[
\begin{aligned}
 D_3&=D_4=-1,\qquad D_5=-1-2^5=-33,\\
 D_6&=-33-2^3(-1)=-25,\qquad D_7=D_8=25,\\
 D_9&=D_{10}=25-2^8=-231.
\end{aligned}
\]
Hence \(\det B=-231-2^{10}=-1255\). In \(A=(I_{10}-B)/2\) the five feedback positions occupy
distinct rows and columns.

\section{Conclusion}

We have proved the conjecture of Arnault \emph{et al.} by
constructing, for every odd \(q\geq3\), a binary ring FCSR with
connection integer \(-q\), a critical path of length one, and a
fan-out of two. For an \(L\)-bit integer \(q\), the algorithm
determines the register length \(n\leq L\) and all feedback
positions in \(O(L)\) time and \(O(L)\) space. In future work,
we will investigate the design of LFSR and NFSR architectures
with short critical paths and low fan-out.

\section*{Acknowledgment}
During preparation and revision of this manuscript, the authors used OpenAI Codex to assist with literature searches, checking analytical calculations, algorithm design, algorithm implementation and testing, and editing English. The authors reviewed and revised the assisted content, remain responsible for independently checking the assisted claims, references and calculations, and accept full responsibility for the article.


\begin{thebibliography}{10}
\providecommand{\url}[1]{#1}
\csname url@samestyle\endcsname
\providecommand{\newblock}{\relax}
\providecommand{\bibinfo}[2]{#2}
\providecommand{\BIBentrySTDinterwordspacing}{\spaceskip=0pt\relax}
\providecommand{\BIBentryALTinterwordstretchfactor}{4}
\providecommand{\BIBentryALTinterwordspacing}{\spaceskip=\fontdimen2\font plus
\BIBentryALTinterwordstretchfactor\fontdimen3\font minus
  \fontdimen4\font\relax}
\providecommand{\BIBforeignlanguage}[2]{{%
\expandafter\ifx\csname l@#1\endcsname\relax
\typeout{** WARNING: IEEEtran.bst: No hyphenation pattern has been}%
\typeout{** loaded for the language `#1'. Using the pattern for}%
\typeout{** the default language instead.}%
\else
\language=\csname l@#1\endcsname
\fi
#2}}
\providecommand{\BIBdecl}{\relax}
\BIBdecl

\bibitem{adic}
A.~Klapper and M.~Goresky, ``2-adic shift registers,'' in \emph{Fast Software
  Encryption ({FSE} 1993)}, ser. Lecture Notes in Computer Science, vol.
  809.\hskip 1em plus 0.5em minus 0.4em\relax Berlin, Germany: Springer, 1994,
  pp. 174--178.

\bibitem{klapper}
------, ``Feedback shift registers, 2-adic span, and combiners with memory,''
  \emph{J. Cryptology}, vol.~10, no.~2, pp. 111--147, 1997.

\bibitem{revisiting}
F.~Arnault, T.~Berger, M.~Minier, and B.~Pousse, ``Revisiting {LFSRs} for
  cryptographic applications,'' \emph{IEEE Trans. Inf. Theory}, vol.~57,
  no.~12, pp. 8095--8113, Dec. 2011.

\bibitem{rajski}
J.~Rajski, M.~Trawka, J.~Tyszer, and B.~W{\l}odarczak, ``Hybrid ring generators
  for in-system testing,'' \emph{J. Electron. Test.}, vol.~41, pp. 241--253,
  2025.

\bibitem{pan}
Y.~Pan, J.~Zhong, and D.~Lin, ``The equivalence between {Galois} and
  {Fibonacci} {NFSRs},'' \emph{Theor. Comput. Sci.}, vol. 1003, 2024, art. no.
  114620.

\bibitem{goresky}
M.~Goresky and A.~M. Klapper, ``{Fibonacci} and {Galois} representations of
  feedback-with-carry shift registers,'' \emph{IEEE Trans. Inf. Theory},
  vol.~48, no.~11, pp. 2826--2836, Nov. 2002.

\bibitem{sac}
F.~Arnault, T.~P. Berger, C.~Lauradoux, M.~Minier, and B.~Pousse, ``A new
  approach for {FCSRs},'' in \emph{Selected Areas in Cryptography ({SAC}
  2009)}, ser. Lecture Notes in Computer Science, vol. 5867.\hskip 1em plus
  0.5em minus 0.4em\relax Berlin, Germany: Springer, 2009, pp. 433--448.

\bibitem{matrix}
F.~Arnault, T.~P. Berger, and B.~Pousse, ``A matrix approach for {FCSR}
  automata,'' \emph{Cryptogr. Commun.}, vol.~3, no.~2, pp. 109--139, 2011.

\bibitem{ffcsr}
F.~Arnault and T.~P. Berger, ``{F-FCSR}: Design of a new class of stream
  ciphers,'' in \emph{Fast Software Encryption ({FSE} 2005)}, ser. Lecture
  Notes in Computer Science, vol. 3557.\hskip 1em plus 0.5em minus 0.4em\relax
  Berlin, Germany: Springer, 2005, pp. 83--97.

\bibitem{xfcsr}
F.~Arnault, T.~P. Berger, C.~Lauradoux, and M.~Minier, ``{X-FCSR} -- a new
  software oriented stream cipher based upon {FCSRs},'' in \emph{Progress in
  Cryptology---{INDOCRYPT} 2007}, ser. Lecture Notes in Computer Science, vol.
  4859.\hskip 1em plus 0.5em minus 0.4em\relax Berlin, Germany: Springer, 2007,
  pp. 341--350.

\bibitem{gundaram}
P.~K. Gundaram, A.~N. Tentu, N.~Guntupalli, and N.~Yerukala, ``Design and
  analysis of a new stream cipher based on ring {FCSR} automaton,'' \emph{Int.
  J. Comput. Digit. Syst.}, vol.~14, no.~1, pp. 233--243, 2023.

\bibitem{gluon}
T.~P. Berger, J.~D'Hayer, K.~Marquet, M.~Minier, and G.~Thomas, ``The {GLUON}
  family: A lightweight hash function family based on {FCSRs},'' in
  \emph{Progress in Cryptology---{AFRICACRYPT} 2012}, ser. Lecture Notes in
  Computer Science, vol. 7374.\hskip 1em plus 0.5em minus 0.4em\relax Berlin,
  Germany: Springer, 2012, pp. 306--323.

\bibitem{tbahriti}
S.-E. Tbahriti and N.~Boughanmi, ``Efficient classification for intelligent and
  robust satellite image encryption,'' \emph{IEEE J. Sel. Topics Appl. Earth
  Observ. Remote Sens.}, vol.~18, pp. 26\,201--26\,218, 2025.

\bibitem{bouhnik}
M.~Bouhnik, A.~Derbal, A.~Mokrane, and S.~Bouriah, ``Pseudo-random number
  generators based on quartic vectorial {FCSR},'' \emph{Cryptogr. Commun.},
  vol.~18, no.~3, pp. 831--899, 2026.

\bibitem{largeperiod}
A.~Klapper and M.~Goresky, ``Large period nearly {deBruijn} {FCSR} sequences,''
  in \emph{Advances in Cryptology---{EUROCRYPT} '95}, ser. Lecture Notes in
  Computer Science, vol. 921.\hskip 1em plus 0.5em minus 0.4em\relax Berlin,
  Germany: Springer, 1995, pp. 263--273.

\bibitem{arithmetic}
M.~Goresky and A.~Klapper, ``Arithmetic crosscorrelations of feedback with
  carry shift register sequences,'' \emph{IEEE Trans. Inf. Theory}, vol.~43,
  no.~4, pp. 1342--1345, Jul. 1997.

\bibitem{edemskiy}
V.~A. Edemskiy, ``On the ideal arithmetic autocorrelation of binary {FCSR}
  sequences,'' \emph{Probl. Inf. Transm.}, vol.~61, no.~2, pp. 211--218, 2025.

\bibitem{fast}
Z.~Lin, D.~Pei, D.~Lin, and X.~Zhang, ``Fast construction of binary ring
  {FCSRs} for hardware stream ciphers,'' \emph{Des. Codes Cryptogr.}, vol.~86,
  no.~4, pp. 939--953, 2018.

\bibitem{pei}
D.~Pei, Z.~Lin, and X.~Zhang, ``Construction of transition matrices for ternary
  ring feedback with carry shift registers,'' \emph{IEEE Trans. Inf. Theory},
  vol.~61, no.~5, pp. 2942--2951, May 2015.

\bibitem{diffusion}
Z.~Lin, D.~Lin, and D.~Pei, ``Practical construction of ring {LFSRs} and ring
  {FCSRs} with low diffusion delay for hardware cryptographic applications,''
  \emph{Cryptogr. Commun.}, vol.~9, no.~4, pp. 431--443, 2017.

\bibitem{hankerson}
D.~Hankerson, A.~Menezes, and S.~Vanstone, \emph{Guide to Elliptic Curve
  Cryptography}.\hskip 1em plus 0.5em minus 0.4em\relax New York, NY, USA:
  Springer, 2004.

\end{thebibliography}
\end{document}